\documentclass[11pt]{article}
\usepackage[T1]{fontenc}
\usepackage{lmodern}
\usepackage[letterpaper,margin=1in]{geometry}
\usepackage{amsmath,amssymb,amsthm,booktabs,microtype}
\usepackage{tikz}
\usepackage[hidelinks]{hyperref}
\hypersetup{pdftitle={A 2-approximation for UFP-cover with at most two heights per edge},
 pdfauthor={Mingrui Li},
 pdfsubject={A deterministic rounding algorithm for weighted unsplittable flow cover on a path},
 pdfkeywords={UFP-cover, approximation algorithms, interval covering, linear programming}}
\ifdefined\pdfsuppressptexinfo\pdfsuppressptexinfo=15\fi
\newtheorem{theorem}{Theorem}
\newtheorem{lemma}{Lemma}
\newtheorem{proposition}{Proposition}

\newcommand{\A}{\mathcal A}
\newcommand{\HH}{\mathcal H}
\newcommand{\F}{\mathcal F}
\newcommand{\OPT}{\mathrm{OPT}}
\newcommand{\LP}{\mathrm{LP}}
\newcommand{\cost}{\operatorname{cost}}
\newcommand{\floor}[1]{\left\lfloor #1\right\rfloor}
\newcommand{\doi}[1]{\href{https://doi.org/#1}{\nolinkurl{doi:#1}}}

\title{A 2-approximation for UFP-cover\\with at most two heights per edge}
\author{Mingrui Li\\[2pt]
Northwestern University\\[2pt]
\href{mailto:mingruili2027@u.northwestern.edu}{\texttt{mingruili2027@u.northwestern.edu}}}
\date{December 2026}

\begin{document}
\maketitle

\begin{abstract}
In weighted unsplittable flow cover on a path, tasks of fixed heights
cover intervals of edges. For any fixed positive integer $p$, we give a deterministic
polynomial-time $p$-approximation when at most $p$ distinct heights occur on each
edge. Two heights per edge thus suffice for a factor of two even with arbitrarily
many heights overall. We round the marginals of local feasible sets to integer
quotas and meet them by a minimum-cost circulation per height. The factor of two
is tight for this rounding rule before pruning.
\end{abstract}

\section{Introduction}\label{sec:intro}
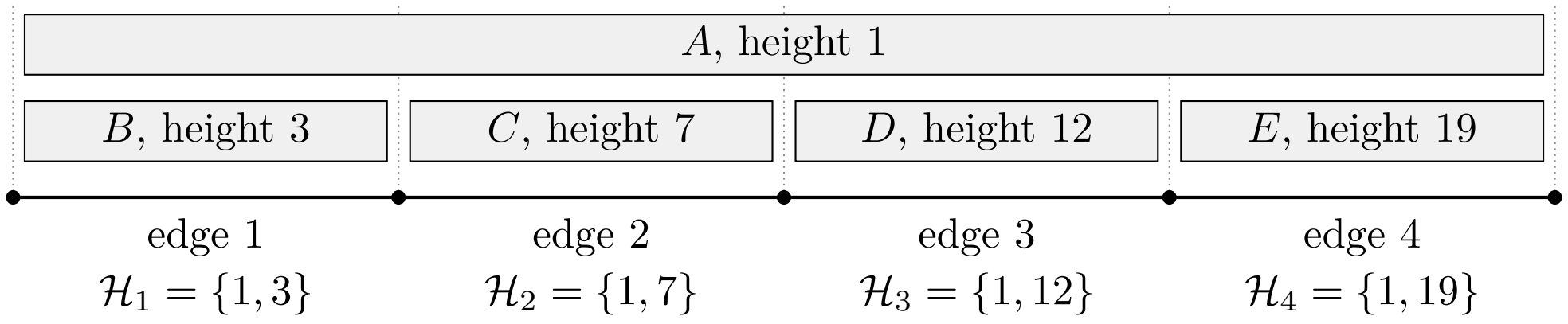
\begin{figure}[t]
\centering
\begin{tikzpicture}[x=3.2cm,y=1cm,
  bar/.style={draw,fill=black!6},
  every node/.style={font=\small}]
  \foreach \x in {0,...,4}
    \draw[densely dotted,black!45] (\x,0) -- (\x,1.62);
  \draw[bar] (0.03,1.02) rectangle (3.97,1.52);
  \node at (2,1.27) {$A$, height $1$};
  \foreach \i/\n/\h in {1/B/3,2/C/7,3/D/12,4/E/19}{
    \draw[bar] (\i-0.97,0.3) rectangle (\i-0.03,0.8);
    \node at (\i-0.5,0.55) {$\n$, height $\h$};
    \node at (\i-0.5,-0.33) {edge $\i$};
    \node at (\i-0.5,-0.8) {$\HH_{\i}=\{1,\h\}$};
  }
  \draw[thick] (0,0) -- (4,0);
  \foreach \x in {0,...,4}
    \fill (\x,0) circle (1.7pt);
\end{tikzpicture}
\caption{Five heights globally, two per edge. Each new edge can carry $A$ and one new height.}
\label{fig:heights}
\end{figure}

In weighted unsplittable flow cover (UFP-cover), the path has
edges $e=1,\ldots,m$ with explicit demands $b_e\ge0$. Each of $n$ tasks covers a
nonempty interval $I_i=[\ell_i,r_i]$ of edges at a fixed height $h_i>0$.
Selecting task $i$ costs $c_i\ge0$ once and contributes $h_i$ to every edge
in $I_i$. All numerical data are binary-encoded rationals. The optimum is
\begin{equation}
  \OPT=\min_{S\subseteq\{1,\ldots,n\}}
  \left\{\sum_{i\in S}c_i\ \middle|\
    \sum_{i\in S:\,e\in I_i}h_i\ge b_e\quad\text{for all }e\right\}.
  \label{eq:problem}
\end{equation}
Write $\A_e=\{i:e\in I_i\}$ and $\HH_e=\{h_i:i\in\A_e\}$.
Set $p=\max_e|\HH_e|$ (see Figure~\ref{fig:heights}).
If all demands vanish, return the empty set. If all tasks together
fall short on any edge, report infeasibility. We may now assume $p\ge1$.

\begin{theorem}\label{thm:main}
For every fixed positive integer $p$, weighted UFP-cover with at most
$p$ distinct heights per edge admits a deterministic polynomial-time
$p$-approximation. In particular, $p\le2$ gives a factor of two.
\end{theorem}

\subsection{Related work}
Bar-Noy et al.~\cite{barnoy} gave a 4-approximation for
general UFP-cover. Markakis et al.~\cite[Secs.~3, 5]{mpt} identify an equivalent
interval covering problem and cite a factor of three due to Mondal~\cite{mondal}.
H\"ohn et al.~\cite{hmw} give a quasi-polynomial time approximation scheme
for quasi-polynomially bounded task sizes.

For unit costs, Cristi, Mari and Wiese~\cite[Thm.~2]{cmw} give an exact algorithm
parameterized jointly by the solution size and the global number of heights.
Our algorithm allows both parameters to grow and handles arbitrary nonnegative
costs without resource augmentation (cf.~\cite{cristi}).

Markakis et al.~\cite[Sec.~6]{mpt} asked about the complexity of the
case of two heights globally. A manuscript by Vu-Le~\cite{vule} reports
strong NP-completeness for offline caching with two page sizes, a related
special case~\cite{barnoy,cristi}. Our result concerns approximation under
a local restriction.

\section{A local relaxation with shared marginals}\label{sec:lp}
For each edge $e$, let $\F_e$ be the family of subsets of $\A_e$ that meet
the demand on $e$. With $\mathbf 1_T$ denoting the indicator vector of $T$
on $\A_e$, solve
\begin{equation}
 \LP=\min_{z\in[0,1]^n}\left\{\sum_i c_iz_i\ \middle|\
 z|_{\A_e}\in\operatorname{conv}\{\mathbf 1_T:T\in\F_e\}
 \quad\text{for all }e\right\}.
 \label{eq:lp}
\end{equation}
Every cover $S$ induces a feasible vector by taking $T=S\cap\A_e$ at
each edge, so $\LP\le\OPT$. Conversely, at any feasible $z$ each edge
admits a distribution over $T\in\F_e$ with $\Pr(i\in T)=z_i$ for $i\in\A_e$.
Only the marginals are shared. No joint distribution over covers is assumed.

\paragraph{Polynomial formulation.}
Order the $d_e=|\A_e|$ tasks on edge $e$.
In layer $j$ of an acyclic network, record the counts of selected tasks
of each height in $\HH_e$ among the first $j$ tasks. Start at the zero
vector. At task $i$, a skip arc preserves the counts and a take arc
increments the coordinate for $h_i$. Connect a final state $q$ to a
common sink exactly when $\sum_{h\in\HH_e} hq_h\ge b_e$.

Send one unit of nonnegative flow from the start to the sink.
For each $i\in\A_e$, equate the total flow on the take arcs at its layer
to the same variable $z_i$ used on every other edge it crosses.
Every accepted path specifies a feasible subset, and each feasible subset
defines such a path. Flow decomposition in this acyclic network therefore
gives exactly the convex hull in~\eqref{eq:lp}.

\paragraph{Size of the relaxation.}
There are at most $(d_e+1)^{|\HH_e|}$ states
in each of $d_e+1$ layers, with at most two outgoing arcs per state.
This gives $O(\sum_e(d_e+1)^{p+1})$ variables and constraints overall,
or $O(m(n+1)^3)$ for $p\le2$. The states count tasks, so large heights
affect only the bit complexity of the acceptance tests. For fixed $p$
the rational LP has polynomial encoding length and can be solved exactly
in polynomial time.

\section{Turning fractions into integer counts}\label{sec:quota}
Fix an optimal $z$ of~\eqref{eq:lp}. Write $\A_{e,h}=\{i\in\A_e:h_i=h\}$. In exact arithmetic set
\begin{equation}
 u_i=\min\{1,pz_i\},\qquad
 t_{e,h}=\floor{\sum_{i\in\A_{e,h}}u_i}.
 \label{eq:quota}
\end{equation}

\begin{lemma}\label{lem:quota}
For every edge $e$, the quotas in~\eqref{eq:quota} satisfy
$\sum_{h\in\HH_e} h\,t_{e,h}\ge b_e$.
\end{lemma}

\begin{proof}
Fix $e$ and draw $T$ from its local distribution.
For $h\in\HH_e$, let $F=\{i\in\A_{e,h}:pz_i\ge1\}$ and
$R=\A_{e,h}\setminus F$. Put $X=|T\cap R|$ and
$\mu=\mathbb E X=\sum_{i\in R}z_i$. Then $t_{e,h}=|F|+\lfloor p\mu\rfloor$
and $|T\cap\A_{e,h}|\le|F|+X$. Markov's inequality gives
\begin{equation}
 \Pr\bigl(|T\cap\A_{e,h}|>t_{e,h}\bigr)
 \le\Pr\bigl(X\ge\lfloor p\mu\rfloor+1\bigr)
 \le\frac{\mu}{\lfloor p\mu\rfloor+1}<\frac1p .
 \label{eq:markov}
\end{equation}
Indeed $\lfloor p\mu\rfloor+1>p\mu$, including when $\mu=0$.
A union bound over at most $p$ heights gives a probability strictly below
one that any quota is exceeded. No independence is needed. Thus some
$T\in\F_e$ uses at most $t_{e,h}$ tasks of each height $h$, giving
\[
 b_e \le \sum_{i\in T} h_i
     = \sum_{h\in\HH_e} h\,|T\cap\A_{e,h}|
     \le \sum_{h\in\HH_e} h\,t_{e,h} .
 \qedhere
\]
\end{proof}

\paragraph{Locality.}
The witnessing set $T$ may differ from edge to edge.
In Section~\ref{sec:circ} we select at least these counts simultaneously on all edges.

\section{Realizing the counts along the path}\label{sec:circ}
For each height $h$, let $J_h=\{i:h_i=h\}$. Find a cheapest set
$S_h\subseteq J_h$ covering each edge $e$ with \emph{at least} $t_{e,h}$ tasks.
Missing heights have quota zero.

\paragraph{One circulation per height.}
On vertices $0,\ldots,m$, give arc
$(e-1,e)$ bounds $[t_{e,h},|J_h|]$, cost zero and flow $f_e$. Each task
$i\in J_h$ gives a return arc $(r_i,\ell_i-1)$ with bounds $[0,1]$, cost
$c_i$ and flow $y_i$. The return arcs entering $\{0,\ldots,e-1\}$ correspond
exactly to tasks covering $e$. Balancing this cut gives
\begin{equation}
 f_e=\sum_{i\in\A_{e,h}}y_i .
 \label{eq:circulation}
\end{equation}
Conversely, each return arc and its forward path form a cycle.
Sending $u_i$ units around each such cycle is feasible by~\eqref{eq:quota}.
Integral bounds guarantee an integral minimum-cost circulation. Its unit
return arcs give $S_h$ with $\cost(S_h)\le\sum_{i\in J_h}c_i u_i$.

\begin{proof}[Proof of Theorem~\ref{thm:main}]
Return $S=\bigcup_h S_h$. On every edge,
\[
 \sum_{i\in S\cap\A_e}h_i
 =\sum_{h\in\HH_e}h\,|S_h\cap\A_{e,h}|
 \ \ge\ \sum_{h\in\HH_e}h\,t_{e,h}\ \ge\ b_e .
\]
Each task belongs to exactly one $J_h$, regardless of its span. Thus
\begin{equation}
 \cost(S)=\sum_h\cost(S_h)
 \le \sum_i c_i u_i
 \le p\sum_i c_i z_i
 =p\,\LP\le p\,\OPT .
 \label{eq:cost}
\end{equation}

For fixed $p$, the LP and at most $n$ circulations, each with $m+1$ vertices
and at most $m+n$ arcs, take deterministic polynomial time. Lemma~\ref{lem:quota} requires
no sampling in the algorithm.
\end{proof}

\section{How tight is the factor of two?}\label{sec:tight}
\begin{proposition}\label{prop:tight}
For any fixed pair of rational heights $0<a<b$, the cost
ratio of the algorithm in~\eqref{eq:quota}--\eqref{eq:cost} approaches
two on a three-edge path, even with a unique optimal LP solution.
\end{proposition}

\begin{proof}
Let the demands be $(a,b,a)$ and take an integer $k\ge2$.
The tasks and local constraints are given below.
\begin{center}
\begin{minipage}{.47\linewidth}
\centering\small
\begin{tabular}{@{}cccc@{}}
\toprule
Task & Edges & Height & Cost\\
\midrule
$A$ & $[1,2]$ & $b$ & $k$\\
$B$ & $[2,3]$ & $b$ & $k$\\
$C$ & $[1,3]$ & $a$ & $2k-1$\\
\bottomrule
\end{tabular}
\end{minipage}%
\begin{minipage}{.51\linewidth}
\centering
$\begin{aligned}
\text{Edge 1}\quad &z_A+z_C\ge1,\\
\text{Edge 2}\quad &z_A+z_B\ge1,\\
\text{Edge 3}\quad &z_B+z_C\ge1.
\end{aligned}$
\end{minipage}
\end{center}
The rows give the exact local hulls within the unit box. Edge 2 needs
$A$ or $B$ since $C$ alone falls short. Each outer edge needs one of its
two tasks. Multiplying the rows by $k-\tfrac12,\tfrac12,k-\tfrac12$ and
adding gives a cost lower bound of $2k-\tfrac12$, attained at
$(1/2,1/2,1/2)$. All multipliers are positive, so every optimum makes all
rows tight, uniquely determining this point.

The cheapest cover is $\{A,B\}$ at cost $2k$. Doubling sets every $u_i=1$.
The quotas on edge 2 then require both tall tasks and the short one, so
\[
 \frac{\cost(S)}{\OPT}=\frac{4k-1}{2k}=2-\frac{1}{2k}.
 \qedhere
\]
\end{proof}

This bound concerns the rounding rule alone. Deleting $C$ recovers the
optimum here, and $\OPT/\LP$ tends to one.

\section{A limitation of knapsack-cover inequalities}\label{sec:kc}
Consider a single edge of demand 3 and four tasks with heights and costs
both equal to $(2,2,2,3)$. The vector $z=(3/10,3/10,3/10,2/5)$
has cost 3 and satisfies all standard knapsack-cover inequalities~\cite{carr}.
For a preselected set $F$ of height below 3, these require
$\sum_{i\notin F}\min\{h_i,D_F\}z_i\ge D_F$ with
$D_F=3-\sum_{i\in F}h_i$.

For $F=\varnothing$ the left side is 3. For a single small task it is
$3/10+3/10+2/5=1$. These are all nontrivial cases. The empty-set constraint also bounds the
cost from below by 3, so this vector is optimal for that relaxation.

Yet~\eqref{eq:quota} with $p=2$ gives counts 1 and 0, covering only 2.
Every feasible subset takes either the large task or at least two small
ones. Hence the local hull requires $z_1+z_2+z_3+2z_4\ge2$.
The point above gives $17/10$. Thus the rule can fail at an optimal point of the weaker LP.

\section{Context}\label{sec:context}
\paragraph{Origin.}
The author's earlier working note on top-$k$ certificates~\cite{note}
(Lemma~1, revision \texttt{b0fa809}) states a general grouping lemma
and gives the case of two heights globally. Theorem~\ref{thm:main} follows by taking
one label per height and scale $p$ for every label. We give the path
algorithm explicitly and analyze its limitations in Sections~\ref{sec:tight} and~\ref{sec:kc}.

\paragraph{Technique.}
Grouping and scaling goes back to Kolliopoulos and
Stein~\cite{ks} and was applied to covering in~\cite{kol,cgk}.
Here we group by exact height. The local hulls and Lemma~\ref{lem:quota} allow a
scaling factor equal to the maximum number of groups on a single edge.

\paragraph{Use of AI tools.}
AI systems (ChatGPT by OpenAI and Claude by Anthropic) were used throughout
this work: in finding the rounding argument and its proof, in checking the
proof, in writing the programs that compare the rounding with exact optima on
small instances, and in preparing this manuscript. The author takes
responsibility for the entire paper.


\begin{thebibliography}{12}
\bibitem{barnoy} A.~Bar-Noy, R.~Bar-Yehuda, A.~Freund, J.~Naor, and B.~Schieber.
A unified approach to approximating resource allocation and scheduling.
\emph{Journal of the ACM}, 48(5):1069--1090, 2001.
\doi{10.1145/502102.502107}.

\bibitem{carr} R.~D. Carr, L.~K. Fleischer, V.~J. Leung, and C.~A. Phillips.
Strengthening integrality gaps for capacitated network design and covering problems.
In \emph{Proceedings of the 11th Annual ACM-SIAM Symposium on Discrete Algorithms (SODA)},
pages 106--115, 2000.

\bibitem{cgk} D.~Chakrabarty, E.~Grant, and J.~K\"onemann.
On column-restricted and priority covering integer programs.
In \emph{Integer Programming and Combinatorial Optimization (IPCO)},
pages 355--368, 2010. \doi{10.1007/978-3-642-13036-6_27}.
Full version: \href{https://arxiv.org/abs/1003.1507}{arXiv:1003.1507}.

\bibitem{cmw} A.~Cristi, M.~Mari, and A.~Wiese.
Fixed-parameter algorithms for unsplittable flow cover.
In \emph{Proceedings of the 37th International Symposium on Theoretical Aspects
of Computer Science (STACS)}, volume 154 of \emph{LIPIcs}, pages 42:1--42:17, 2020.
\doi{10.4230/LIPIcs.STACS.2020.42}.

\bibitem{cristi} A.~Cristi and A.~Wiese.
Better approximations for general caching and UFP-cover under resource augmentation.
In \emph{Proceedings of the 37th International Symposium on Theoretical Aspects
of Computer Science (STACS)}, volume 154 of \emph{LIPIcs}, pages 44:1--44:14, 2020.
\doi{10.4230/LIPIcs.STACS.2020.44}.

\bibitem{hmw} W.~H\"ohn, J.~Mestre, and A.~Wiese.
How unsplittable-flow-covering helps scheduling with job-dependent cost functions.
\emph{Algorithmica}, 80(4):1191--1213, 2018.
\doi{10.1007/s00453-017-0300-x}.

\bibitem{kol} S.~G. Kolliopoulos.
Approximating covering integer programs with multiplicity constraints.
\emph{Discrete Applied Mathematics}, 129(2--3):461--473, 2003.

\bibitem{ks} S.~G. Kolliopoulos and C.~Stein.
Approximation algorithms for single-source unsplittable flow.
\emph{SIAM Journal on Computing}, 31(3):919--946, 2001.

\bibitem{note} M.~Li.
Approximating minimum certificates for top-$k$ aggregates.
Working note, December 2026, revision \texttt{b0fa809}.
\url{https://github.com/Mingsup/topk-aggregate-certificates/blob/b0fa8097b1f30cd48331d63502842eeeed271fe7/paper/group_rounding.pdf}.

\bibitem{mpt} E.~Markakis, G.~Papasotiropoulos, and A.~Tsikiridis.
On improved interval cover mechanisms for crowdsourcing markets.
In \emph{Algorithmic Game Theory (SAGT)}, pages 94--112, 2022.
\doi{10.1007/978-3-031-15714-1_6}.

\bibitem{mondal} S.~A. Mondal.
Improved algorithm for resource allocation problems.
\emph{Asia-Pacific Journal of Operational Research}, 35(1), 2018.
\doi{10.1142/S0217595918500069}.

\bibitem{vule} T.-A. Vu-Le.
Strong NP-completeness of offline caching with any two page sizes.
Manuscript, December 2026, revision \texttt{1099567}.
\url{https://github.com/vltanh/lean4-two-size-caching/blob/1099567272704467442d2c5515b36d87787fc0c5/docs/paper/main.pdf}.
\end{thebibliography}
\end{document}